\documentclass[preprints,review,accept,moreauthors]{Definitions/mdpi} 

\firstpage{1} 
\pubvolume{1}
\issuenum{1}
\articlenumber{0}
\pubyear{2026}
\copyrightyear{2026}
\datereceived{ } 
\daterevised{ } 
\dateaccepted{ } 
\datepublished{ } 
\longauthorlist{yes}

\usepackage{graphicx}
\Title{Status and developments in $\Omega$ baryon spectroscopy}

\Author{Si-Qiang Luo $^{1,2,3,4}$ and Fu-Lai Wang $^{1,2,3,4}$}

\address{%
$^1$ \quad School of Physical Science and Technology, Lanzhou University, Lanzhou 730000, China\\
$^2$ \quad Lanzhou Center for Theoretical Physics, Key Laboratory of Theoretical Physics of Gansu Province, Key Laboratory of Quantum Theory and Applications of MoE, Gansu Provincial Research Center for Basic Disciplines of Quantum Physics, Lanzhou University, Lanzhou 730000, China\\
$^3$ \quad MoE Frontiers Science Center for Rare Isotopes, Lanzhou University, Lanzhou 730000, China\\
$^4$ \quad Research Center for Hadron and CSR Physics, Lanzhou University and Institute of Modern Physics of CAS, Lanzhou 730000, China
}

\corres{Correspondence: luosiqiang@lzu.edu.cn; wangfulai@lzu.edu.cn}

\abstract{
The light-flavor baryon system plays an important role in hadron physics. Because the $\Omega^-$ baryon consists of three strange quarks ($sss$), its wave function exhibits a high degree of symmetry, which is essential for understanding its internal structure and the strong interaction. So far, only six $\Omega^-$ states are collected by the Particle Data Group (PDG), namely $\Omega^-$, $\Omega(2012)^-$, $\Omega(2109)^-$, $\Omega(2250)^-$, $\Omega(2380)^-$, and $\Omega(2470)^-$. Nevertheless, the classifications and spin-parity quantum numbers of the $\Omega^-$ excited states remain highly controversial. Moreover, compared with the quark-model predictions, the number of observed states is still rather limited. We therefore look forward to the discovery of more $\Omega^-$ particles in future experiments, which would help establish a more complete picture of the $\Omega^-$ family.
}


\begin{document}

\section{Introduction}\label{sec:introduction}

Light baryon spectroscopy provides a direct window to study the hadronic structures and strong interactions. In the 1960s, the classifications of the observed hadrons with $\rm SU(3)$ flavor symmetry were performed~\cite{Gell-Mann:1962yej,Gell-Mann:1961omu,Neeman:1961jhl,Okubo:1961jc,Gell-Mann:1964ewy,Zweig:1964ruk,Zweig:1964jf}. The significant fruit of this approach is the prediction of $\Omega^-$ and confirmed by the experiments~\cite{Barnes:1964pd}, which verified the completeness of this framework.

Among all baryons, the $\Omega$ states have a special structure. The $\Omega^-$ baryons have three strange quarks ($sss$), which ground state satisfies spin-parity with $J^P=3/2^+$. The major property of the $\Omega$ baryons is that the combined color-flavor-spin-spatial wave functions should be fully anti-symmetric. As a consequence, the wave functions exhibit a much difference to the $N$, $\Lambda$, $\Sigma$, and $\Xi$ states but is similar to the $\Delta$. Since these natures, the $\Omega$ baryons could provide valuable information of the hadronic structures and quark-quark interactions. Interested readers could refer to Refs.~\cite{Menapara:2026fln,Crede:2024hur,Klempt:2009pi,Crede:2013kia,Eichmann:2022zxn,Hyodo:2020czb,Huang:2023jec,Wang:2026daa,Shirotorie:P85202110} for reviews. It not only play a significant role in the spectroscopy of such system, but also provided valuable insights for our research on the similar systems like the $\Delta$ states and the unobserved $\Omega_{ccc}$ and $\Omega_{bbb}$ baryons.

Experimentally, the $\Omega$ spectroscopy is far from completeness. At present, only six $\Omega^-$ states are collected by the PDG~\cite{ParticleDataGroup:2026mpi}, i.e., $\Omega^-$, $\Omega(2012)^-$, $\Omega(2109)^-$, $\Omega(2250)^-$, $\Omega(2380)^-$, and $\Omega(2470)^-$. The masses and widths/lifetime of these states are presented in Table~\ref{tab:Omega}. After the discovery of the $\Omega^-$ in 1964~\cite{Barnes:1964pd}, the $\Omega(2250)^-$, $\Omega(2380)^-$, and $\Omega(2470)^-$ were observed in the 1980s~\cite{Biagi:1985rn,Aston:1987bb,Aston:1988yn}. A great breakthrough is the 2018, the $\Omega(2012)^-$ was observed in the $\Xi \bar{K}$ channel by the Belle Collaboration~\cite{Belle:2018mqs}. And it was also confirmed by the Belle~\cite{Belle:2022mrg,Belle:2021gtf}, BESIII~\cite{BESIII:2024eqk}, and ALICE~\cite{ALICE:2025atb} collaborations. Recently, the BESIII Collaboration observed a new state $\Omega(2109)$ in the $e^+e^-\to \Omega(2109)^-\bar{\Omega} +c.c.$ process~\cite{BESIII:2024eqk}.

On the theoretical side, a series approaches have been employed to describe the $\Omega$ spectrum, such as constituent quark models~\cite{Isgur:1978xj,Isgur:1979be,Chao:1980em,Capstick:1986ter,Menapara:2021vug,Menapara:2024uea,Capstick:2000qj,Luo:2025cqs,Liu:2019wdr,Faustov:2015eba,Pervin:2007wa,Chen:2009de,Menapara:2024wpb,Aerts:1988an,An:2013zoa,An:2014lga,Loring:2001ky}, Regge trajectories~\cite{Menapara:2024uea,Menapara:2021vug,Faustov:2015eba}, Lattice QCD~\cite{Hockley:2024aym,Bulava:2010yg,Hudspith:2024kzk,CLQCD:2015bgi,Engel:2013ig}, QCD sum rules~\cite{Belyaev:1982cd,Su:2024lzy,Aliev:2018syi,Zhang:2025qmg}, Skyrme model~\cite{Oh:2007cr}, and so on. Although the results from these methods are qualitatively similar on the low-lying states, the spectrum differ considerably at the higher excited states. It is still difficult to cover all observed states under one approach simultaneously. Therefore, there is an urgent need for a systematic and unified description of the $\Omega$ spectrum, so as to connect the theoretical calculations with experimental information.

This review is organized as follows. Following this Introduction, Sec.~\ref{sec:experimental} reviews the experimental observations of the $\Omega^-$ baryons, including the discovery of the ground $\Omega^-$ and the subsequent observations of its excited states in various productions and decay channels. In Sec.~\ref{sec:theoretical}, we summarize the theoretical studies of the $\Omega^-$ spectroscopy, with emphasis on the quark-model classifications and the interpretations of the observed states. Finally, Sec.~\ref{sec:summary} is devoted to a brief summary and outlook.

\begin{table}
\centering
\caption{The observed $\Omega^-$ baryons collected by PDG~\cite{ParticleDataGroup:2026mpi}.}
\label{tab:Omega}
\renewcommand\arraystretch{1.5}
\begin{tabular*}{\textwidth}{@{\extracolsep{\fill}}lcc}
\toprule[1.00pt]
States            & Masses (MeV)               & Widths (MeV) / Lifetime                         \\
\midrule[0.75pt]
$\Omega^-$        &$1672.45 \pm 0.29       $ &$\tau = (0.821 \pm 0.011) \times 10^{-10}~{\rm s}$ \\
$\Omega(2012)^-$  &$2012.9  \pm 0.4        $ &$6.3 \pm 2.0                                     $ \\
$\Omega(2109)^-$  &$2108.5  \pm 5.2 \pm 0.9$ &$18.3 \pm 16.4 \pm 5.7                           $ \\
$\Omega(2250)^-$  &$2252    \pm 9          $ &$55 \pm 18                                       $ \\
$\Omega(2380)^-$  &$\approx 2380           $ &$26 \pm 23                                       $ \\
$\Omega(2470)^-$  &$2474    \pm 12         $ &$72 \pm 33                                       $ \\
\bottomrule[1.00pt]
\end{tabular*}
\end{table}

\section{The observations of $\Omega^-$ baryons in experiments.}\label{sec:experimental}

In 1964, the first $\Omega^-$ baryon was observed by BNL~\cite{Barnes:1964pd} in the process of
\begin{equation}
K^- + p \to \Omega^- +K^+ +K^0.
\end{equation}
In PDG~\cite{ParticleDataGroup:2026mpi}, the mass and lifetime of the $\Omega^-$ are
\begin{equation}
\begin{split}
   m=&1672.45\pm0.29~{\rm MeV},\\
\tau=&(0.821 \pm 0.011)\times 10^{-10}~{\rm s}.
\end{split}
\end{equation}

In 1986, Ref.~\cite{Biagi:1985rn} first reported two excited $\Omega^-$ states $\Omega(2250)$ and $\Omega(2380)$ in the $\Xi^-\pi^+K^-$ channel. The masses and widths were measured as
\begin{equation}
\begin{split}
     m_{\Omega(2250)}=&2251\pm12~{\rm MeV},\\
\Gamma_{\Omega(2250)}=&  48\pm20~{\rm MeV},\\
\end{split}
\end{equation}
and
\begin{equation}
\begin{split}
     m_{\Omega(2380)}=&2384\pm12~{\rm MeV},\\
\Gamma_{\Omega(2380)}=&  26\pm23~{\rm MeV}.\\
\end{split}
\end{equation}
The relative decay branching ratios are obtained as
\begin{equation}
\begin{split}
{\rm B}(\Omega(2250)\to \Xi^0(1530)K^-)/{\rm B}(\Omega(2250)\to \Xi^- \pi^+ K^-) =& 0.70 \pm 0.20,\\
{\rm B}(\Omega(2380)\to \Xi^0(1530)K^-)/{\rm B}(\Omega(2380)\to \Xi^- \pi^+ K^-) \leq& 0.44~{\rm (90\%~C.L.)},\\
{\rm B}(\Omega(2380)\to \Xi^-K^0(892))/{\rm B}(\Omega(2380)\to \Xi^- \pi^+ K^-) =& 0.5 \pm 0.3.\\
\end{split}
\end{equation}
In 1987, the $\Omega(2250)$ was confirmed by the interaction $K^-p\to \Omega(2250)+{\rm anything }$~\cite{Aston:1987bb}. The mass and width are
\begin{equation}
\begin{split}
     m_{\Omega(2250)}=& 2253 \pm 13~{\rm MeV},\\
\Gamma_{\Omega(2250)}=&  81  \pm 38~{\rm MeV}.\\
\end{split}
\end{equation}
In addition, Ref.~\cite{Aston:1987bb} also reported a structure around 2.56 GeV, the masses and widths are
\begin{equation}
\begin{split}
     m =& 2561 \pm 50 ~{\rm MeV},\\
\Gamma =& 124 \pm 94~{\rm MeV}.
\end{split}
\end{equation}
However it was only observed with $\sim$2$\sigma$ significance and was not collected in PDG~\cite{ParticleDataGroup:2026mpi}.

In 1988, Ref.~\cite{Aston:1988yn} reported $\Omega(2470)^-$ in $K^-p$ interaction, which is observed in the $\Omega^-\pi^+\pi^-$ decay channel. The mass and width of $\Omega(2470)^-$ are
\begin{equation}
\begin{split}
     m_{\Omega(2470)}=&2474 \pm 12 ~{\rm MeV},\\
\Gamma_{\Omega(2470)}=& 72  \pm 33 ~{\rm MeV}.\\
\end{split}
\end{equation}

After a long break in 2018, the Belle Collaboration observed a new state $\Omega(2012)$ in $\Xi^0 K^-$ and $\Xi^- K_S^0$ channels~\cite{Belle:2018mqs}. The mass and width are
\begin{equation}
\begin{split}
     m_{\Omega(2012)}=&2012.4\pm0.7({\rm stat.})\pm 0.6({\rm syst.})~{\rm MeV},\\
\Gamma_{\Omega(2012)}=&6.4^{+2.5}_{-2.0}({\rm stat.})\pm 1.6({\rm syst.})~{\rm MeV}.\\
\end{split}
\end{equation}
In 2019, the Belle Collaboration searched for $\Omega(2012)$ in the $K\pi\Xi$ channel~\cite{Belle:2019zco}. However, no significant signals were observed, the upper limitation of the branching ratio was given by 
\begin{equation}
{\cal R}_{\Xi \bar{K}}^{\Xi \pi \bar{K}}=\frac{{\cal B}(\Omega(2012)\to \Xi(1530)(\to \Xi\pi)\bar{K})}{{\cal B}(\Omega(2012)\to \Xi \bar{K})}<11.9\%,
\end{equation}
at 90\% confidence level. However, the recent analysis by the Belle Collaboration presented a different result~\cite{Belle:2022mrg}, i.e.,
\begin{equation}
{\cal R}_{\Xi \bar{K}}^{\Xi \pi \bar{K}}= 0.99 \pm 0.26 \pm 0.06.
\end{equation}
Besides the observations above, the $\Omega(2012)$ was also observed by processes of $\Omega_{c}^{0} \to \pi^+\Omega(2012)^- \to \pi^+ (\bar{K}\Xi)^{-}$ in Belle~\cite{Belle:2021gtf}, $e^+e^-\to \Omega(2012)^-\bar{\Omega} +c.c.$ in BESIII~\cite{BESIII:2024eqk}, and LHC $pp$ collisions by ALICE~\cite{ALICE:2025atb}.  

Recently, the BESIII reported evidence for two excited $\Omega$ states at $e^+e^-$ collisions~\cite{BESIII:2024eqk}, the one is $\Omega(2012)$ as introduced above, and the other is the $\Omega(2109)$ in the $e^+e^-\to \Omega(2109)^-\bar{\Omega} +c.c.$. The mass and width of $\Omega(2109)$ are
\begin{equation}
\begin{split}
     m_{\Omega(2109)}=& 2108.5 \pm  5.2_{\rm stat.} \pm 0.9_{\rm syst.} ~{\rm MeV},\\
\Gamma_{\Omega(2109)}=&   18.3 \pm 16.4_{\rm stat.} \pm 5.7_{\rm syst.} ~{\rm MeV}.\\
\end{split}
\end{equation}

\section{The $\Omega$ spectroscopy in theoretical works}\label{sec:theoretical}

In PDG~\cite{ParticleDataGroup:2026mpi}, the spin-parity quantum numbers of the excited $\Omega^-$ have not yet been firmly established. A crucial target in theoretical works is decoding the structures these states. According to the masses, widths, and decay modes, theorists performed a series of works on the observed states. On the one hand, according to the theoretical works, one could obtain some clues of the interpretations of the states. On the other hand, the theoretical calculations could present valuable suggestions to experiments in future.

\begin{figure}
    \centering
    \includegraphics[width=0.3\textwidth]{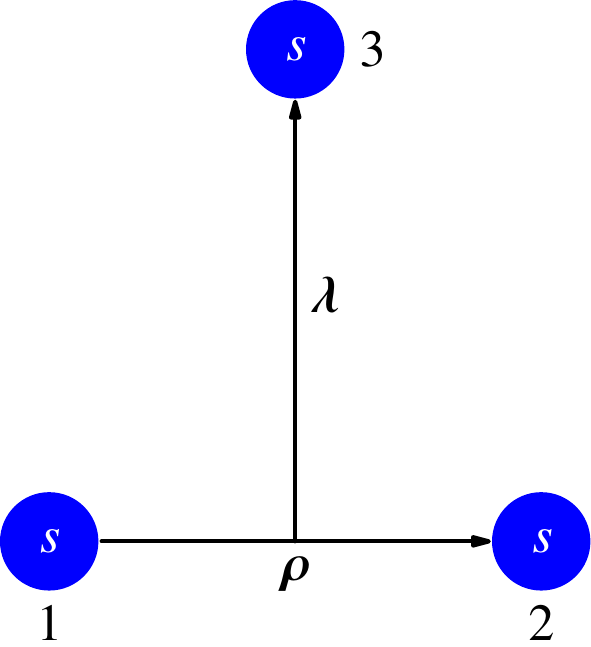}
    \caption{The Jacobi coordinate of the $\Omega$ baryon.}
    \label{fig:Jacobi}
\end{figure}

For a hadron, the wave function generally contains the four parts, i.e., color, flavor, spin, and spatial wave functions. Since a $\Omega$ baryon has three identical quarks, the wave function should be anti-symmetrical. For the color wave function, the expression is
\begin{equation}
\phi^{\rm color}=\frac{rgb-rbg+gbr-grb+brg-bgr}{\sqrt{6}}.
\end{equation}
It is fully anti-symmetrical. The flavor wave function is fully symmetrical, i.e.,
\begin{equation}
\phi^{\rm flavor}=sss.
\end{equation}
In addition, the spin wave function is defined as
\begin{equation}
\chi_{s_{12}S}=[[s_1 s_2]_{s_{12}}s_3]_S.
\end{equation}
In order to make the total wave function anti-symmetrical, the spin-spatial wave functions should be combined symmetrical. In this scheme, different works have different approaches. For examples, Ref.~\cite{Yang:2017qan} employed anti-symmetrization operator to the bases, Ref.~\cite{Zhou:2025fpp} introduced three groups of Jacobi coordinates to ensure the anti-symmetry of the systems. In this review, we introduce the combinations of spin and harmonic oscillator wave functions in $\Omega$ spectroscopy, which follows the studies of Ref.~\cite{Luo:2025cqs} (also see Refs.~\cite{Zhong:2024mnt,Liu:2019vtx,Liu:2019wdr,Wang:2018hmi} for details). The harmonic oscillator wave functions in coordinate and momentum spaces are
\begin{equation}\label{eq:shor}
R_{nlm}(\beta,{\bf r})=\beta^{l+\frac{3}{2}}\sqrt{\frac{2n!}{\Gamma(n+l+\frac{3}{2})}}L_{n}^{l+\frac{1}{2}}(\beta^2r^2) \times r^l{\rm e}^{-\frac{\beta^2 r^2}{2}}Y_{lm}(\hat{\bf r})
\end{equation}
and
\begin{equation}\label{eq:shop}
R_{nlm}(\beta,{\bf p})=\frac{(-1)^n(-{\mathrm i})^l}{\beta^{\frac{3}{2}+l}}\sqrt{\frac{2n!}{\Gamma(n+l+\frac{3}{2})}}L_{n}^{l+\frac{1}{2}}({p^2}/{\beta^2}) p^l{\rm e}^{-\frac{p^2}{2\beta^2}} Y_{l m}(\hat{\bf p}),
\end{equation}
respectively. In Eqs.~(\ref{eq:shor}-\ref{eq:shop}), $n$ and $l$ are radial and orbital quantum numbers, respectively, and $m$ is the third component of the orbital angular momentum. The $\beta$ is a parameter to scale the harmonic oscillator wave function. Since the $\Omega$ is a three-body system, two Jacobi coordinates should introduced, i.e., $\rho$ and $\lambda$, as shown in Fig.~\ref{fig:Jacobi}. The definitions of the Jacobi coordinates are
\begin{equation}
\begin{split}
{\bm \rho}   =&{\bf r}_1-{\bf r}_2,\\
{\bm \lambda}=&\frac{m_1{\bf r}_1+m_2{\bf r}_2}{m_1+m_2}-{\bf r}_3,
\end{split}
\end{equation}
for coordinate space, and
\begin{equation}
\begin{split}
{\bf p}_{\rho}   =&\frac{m_2{\bf p}_1-m_1{\bf p}_2}{m_1+m_2},\\
{\bf p}_{\lambda}=&\frac{m_3({\bf p}_1+{\bf p}_2)-(m_1+m_2){\bf p}_3}{m_1+m_2+m_3},
\end{split}
\end{equation}
for momentum space. For the $\Omega$ baryons, $m_1=m_2=m_3$. Then according to solutions the harmonic oscillator of Schr\"odinger equations with three identical particles, $\beta_\rho$ and $\beta_\lambda$ have the relationship $\beta_\rho =\frac{2}{\sqrt{3}}\beta_\lambda$.

In order to construct a fully anti-symmetric basis, we define
\begin{equation}
\phi^{NLS}_{J^P}=\sum_i c_i \phi_{J^P}^{\alpha_i},
\end{equation}
\begin{equation}
|\phi_{J^P}^{\alpha_i}\rangle=|\phi^{\rm color}\phi^{\rm flavor}[[R_{n_\rho l_\rho}^\rho R_{n_\lambda l_\lambda}^\lambda]_L \chi_{s_{12}S}]_J\rangle,
\end{equation}
where $N=2n_\rho+2n_\lambda+l_\rho+l_\lambda$ is the shell of the system, $\alpha=\{n_\rho, l_\rho, n_\lambda, l_\lambda, s_{12},S\}$ is a quantum number list. In this scheme, we should fix the $NLS$ and select a series of $\alpha$ to satisfy the $J^P$ and $NLS$. Then we define
\begin{equation}
v=\left(\phi_{J^P}^{\alpha_1},~\phi_{J^P}^{\alpha_2},~\phi_{J^P}^{\alpha_3},~\cdots\right)^\dag.
\end{equation}
The condition $(-1)^{l_\rho + s_{12}}=-1$ provides a natural way to enforce anti-symmetry of the wave function under exchange of the first two quarks. Accordingly, we only need to add a prescription that guarantees anti-symmetry between quark 1 and quark 3, and we could obtain the similar results with treatment applies to quarks 2 and 3. We define a quark exchange operator $\hat{\cal P}_{13}$ to exchange the status of quarks 1 and 3 of the basis, then a matrix is obtained with
\begin{equation}
{\cal P}=v \hat{\cal P}_{13} v^\dag.
\end{equation}
Here, we select the eigenvector as $c_i$ with the eigenvalue $-1$ of matrix ${\cal P}$, the obtained $\phi^{NLS}_{J^P}$ is the basis. In calculations, we set a maximum $N$ to search for a search for a series of bases to solve the Schr\"odinger equations. In general, one could find a value $N$, which may occupy dominate component and roughly reflect the mass ranges of the solutions. More details could be found in Ref.~\cite{Luo:2025cqs}.

\subsection{$\Omega(2012)$}

In theoretical studies, the internal structure of the $\Omega(2012)$ remains an open question. Besides its $J^P$ quantum numbers, whether it should be assigned as a conventional baryon or a hadronic molecular state is still under discussion. 

According to theoretical calculations~\cite{Luo:2025cqs,Capstick:1986ter,Liu:2019wdr,Faustov:2015eba,Pervin:2007wa,Chao:1980em,Chen:2009de}, the mass of $\Omega(2012)$ is very close to that of $\Omega(1P)$. Thus the $\Omega(2012)$ is a good candidate of $\Omega(1P)$. The $\Omega(1P)$ have two states, $\Omega(1P,\frac{1}{2}^-)$ and $\Omega(1P,\frac{3}{2}^-)$. In order to further investigate the $\Omega(2012)$, the calculations of the widths is necessary. The $\Omega(1P,\frac{1}{2}^-)\to \Xi \bar{K}$ occurs via $S$-wave with larger decay width, while $\Omega(1P,\frac{3}{2}^-)\to \Xi \bar{K}$ is $D$-wave with small width~\cite{Xiao:2018pwe,Wang:2018hmi,Liu:2019wdr,Arifi:2022ntc,Luo:2025cqs}. Since the $\Omega(2012)$ is a narrow state, the assignment of $\Omega(2012)$ favors $\Omega(1P,\frac{3}{2}^-)$ even more. In this scheme, the excited $\Omega$ state is a popular interpretation~\cite{Xiao:2018pwe,Wang:2018hmi,Liu:2019wdr,Arifi:2022ntc,Zhong:2022cjx,Luo:2025cqs,Su:2024lzy,Su:2025nfa,Aliev:2018syi,Aliev:2018yjo,Aliev:2023erd,Polyakov:2018mow,Wang:2022zja,Wang:2024ozz,Oudichhya:2022off,Hudspith:2024kzk,Hockley:2024aym}.

However, the measurements of the branching ratio of three body decay $\Xi \pi \bar{K}$ to $\Xi \bar{K}$ may change the status. According to the result of Belle Collaboration in 2019~\cite{Belle:2019zco}, ${\cal R}_{\Xi \bar{K}}^{\Xi \pi \bar{K}}$ is very small. In this scheme, the partial width of $\Xi \pi \bar{K}$ is small and match the quark model calculations~\cite{Zhong:2022cjx,Luo:2025cqs,Arifi:2022ntc}. In the calculations of the three-body decay, an intermediate state $\Xi(1530)$ is introduced. The total process is $\Omega^*\to \Xi(1530)\bar{K}\to \Xi \pi \bar{K}$. In this model, the phase space is very small, which may be the reason that the partial width of $\Xi \pi \bar{K}$ is small. But the recent measurement of the branching ratio by the Belle Collaboration~\cite{Belle:2022mrg} gave ${\cal R}_{\Xi \bar{K}}^{\Xi \pi \bar{K}}= 0.99 \pm 0.26 \pm 0.06$, which is dramatically different from the quark model calculations and challenge the assignment of the $\Omega(2012)$.

We also notice that the mass of $\Omega(2012)$ is close to the $\Xi^* \bar{K}$ threshold. Thus a series of theoretical works attempt to explain the $\Omega(2012)$ under the hadronic molecular state~\cite{Valderrama:2018bmv,Pavao:2018xub,Lin:2018nqd,Huang:2018wth,Gutsche:2019eoh,Lin:2019tex,Ikeno:2020vqv,Lu:2020ste,Zeng:2020och,Ikeno:2022jpe,Ikeno:2023wyh,Ikeno:2023uzz,Hu:2022pae,Song:2024ejc,Shen:2025xcq,Xie:2024wbd,Yu:2026qij,Li:2026wck,Lin:2026ypf,Liu:2026zlk,Ji:2024tyo,Ikeno:2026hfk}. In this framework, the mechanism of the decays is different from that of the conventional quark model. The obtained $\Xi \pi \bar{K}$ may occupy a considerable branching ratio in theoretical calculations~\cite{Lin:2018nqd,Huang:2018wth,Ikeno:2023wyh,Lin:2026ypf,Pavao:2018xub,Gutsche:2019eoh,Valderrama:2018bmv,Lu:2020ste,Ikeno:2020vqv}, and it is possible to match the measurement from the Belle Collaboration~\cite{Belle:2022mrg}. Thus the three body decay is an important key to understand the property of $\Omega(2012)$, also see Ref.~\cite{Xie:2024wbd} for a review.

Besides the conventional $\Omega$ and molecular candidate assignment, the mixing of the two component in coupled channel effect offers  a significant approach to the interpretations of $\Omega(2012)$~\cite{Lu:2022puv,Han:2025gkp,Xie:2026jlv,Liu:2026hks,Zhong:2022cjx,Liu:2020yen,Rui-Min:2026wsx}. In this scheme, the $\Xi^*\bar{K}$ component plays crucial roles in three body decay channel $\Xi \pi \bar{K}$.

\subsection{$\Omega(2109)$}

The newly observed $\Omega(2109)$ also aroused wide discussions. Ref.~\cite{Luo:2025cqs} calculated the mass spectrum of the $\Omega$ by harmonic oscillator wave functions, the mass of $\Omega(2109)$ is much higher than that of the $\Omega(1P)$, but a little less than the $\Omega(2S,\frac{3}{2}^+)$. With treatment of the $\Omega(2109)$ as the $\Omega(2S,\frac{3}{2}^+)$ in Ref.~\cite{Luo:2025cqs}, the theoretical width could roughly match the experimental result, but the measured mass is about 50 MeV below the theoretical calculation. On the one hand, some theoretical works such as Refs.~\cite{Chao:1980em,Chen:2009de} obtained lower mass of the $\Omega(2S,\frac{3}{2}^+)$, on the other hand, further experimental searches for more $\Omega$ may provide more valuable information of excited $\Omega$ states. Ref.~\cite{Han:2025gkp} obtained a pole at $(2052\pm20)-(13 \pm 2)i$ MeV extracted from the lattice QCD for the $J^P=\frac{1}{2}^-$, which is related to the $\Omega(2109)$. Since the measured mass gap of $\Omega(2012)$-$\Omega(2109)$ is much larger than that of the theoretical result, Ref.~\cite{Su:2025nfa} proposed that the $\Omega(2109)$ is not the spin-orbit partner of the $\Omega(2012)$. Ref.~\cite{Veloso:2026kii} obtained a pole corresponding to the $J^P=\frac{1}{2}^-$ in agreement with $\Omega(2109)$ by the coupled-channel equations from $K^- \Xi^0$, $\bar{K}^0 \Xi^-$, $K^{*-} \Xi^0$, and $\bar{K}^{*0} \Xi^-$.

\subsection{$\Omega(2250)$, $\Omega(2380)$, $\Omega(2470)$, and $\Omega(2560)$}

For the $N=0$ and $N=1$ states, the masses from different approach have roughly similar results. However, for the $N\geq 2$ states, there exists a significant discrepancy in the theoretical spectroscopy. $\Omega(2250)$, $\Omega(2380)$, $\Omega(2470)$, and $\Omega(2560)$ locate in this region. Unfortunately, experimental information about these states is extremely limited. But based on theoretical calculations, we could still analyze these states qualitatively. According to Refs.~\cite{Luo:2025cqs,Capstick:1986ter,Liu:2019wdr,Faustov:2015eba,Pervin:2007wa,Chao:1980em,Chen:2009de}, the masses for $N=2$ are approximately 2.1$\sim$2.3 GeV, while for $N=3$ lie roughly in the range 2.3$\sim$2.6 GeV. For the $\Omega(2250)$, it is a good candidate of $N=2$. According to the masses of $\Omega(2380)$, $\Omega(2470)$, and $\Omega(2560)$, they may classify as $N=3$ states. But we also note that the mass of $\Omega(2380)$ lies close to the upper limitation of $N=2$ mass range. In addition, the mass of $\Omega(2560)$ is approximate to the lower limitation of $N=3$ masses, thus the $\Omega(2560)$ is likely a higher excited state than $N=3$. Besides the conventional quark models, the $\Omega(2380)$ was also interpreted with the contributions from meson-baryon interactions~\cite{Li:2026wck,Liu:2026zlk}.

\section{Summary}\label{sec:summary}

Three identical strange quarks in the $\Omega^-$ constrain the spin and orbital configurations allowed by permutation symmetry. The ground state has the expected $J^P=3/2^+$, but the spin and parity of its excitations remain experimentally undetermined.

In this review, we have summarized the present status of $\Omega$ spectroscopy from both the experimental and theoretical sides. We introduced the experimental and theoretical studies of $\Omega^-$, $\Omega(2012)^-$, $\Omega(2109)^-$, $\Omega(2250)^-$, $\Omega(2380)^-$, $\Omega(2470)^-$, and $\Omega(2560)$. The internal structure of the $\Omega(2012)$ has attracted considerable attention. Its mass and narrow width are consistent with a $1P$ three-quark state with $J^P=3/2^-$. Its proximity to the $\Xi(1530)\bar{K}$ threshold and the sizable $\Xi\pi\bar{K}$ decay rate measured by Belle~\cite{Belle:2022mrg} have also motivated studies of a possible $\Xi(1530)\bar{K}$ molecular component. Further theoretical and experimental studies of the three-body decay $\Omega(2012) \to \Xi\pi\bar{K}$ will therefore provide important clues to the internal structure of the $\Omega(2012)$. For $\Omega(2109)^-$, its mass may lie between the $\Omega(1P)$ and $\Omega(2S,3/2^+)$ levels~\cite{Luo:2025cqs}, and its nature is still under debate. The higher states $\Omega(2250)^-$, $\Omega(2380)^-$, $\Omega(2470)^-$, and $\Omega(2560)$ have also been discussed, but their classifications remain ambiguous owing to the scarce experimental information.

In summary, the $\Omega$ spectroscopy is far from being complete, and a systematic and unified description connecting theoretical calculations with experimental data is still lacking. Future experiments, especially high-statistics studies at Belle II, BESIII, LHC, and the forthcoming facilities, are expected to discover more $\Omega^-$ states, determine their spin-parity quantum numbers and decay properties, and thereby establish a more complete $\Omega$ family. Such progress will deepen our understanding of the internal structure of the $\Omega$ baryons, the strong interaction between strange quarks, and the symmetry properties of the light-flavor baryon system.

\funding{This work is supported by the National Natural Science Foundation of China under Grants No. 12405097, No. 12405098, No. 12335001, and No. 12247101, the Natural Science Foundation of Gansu Province (No. 26RCKA012 and No. 25JRRA799), the ``111 Center" under Grant No. B20063, the fundamental Research Funds for the Central Universities (lzujbky-2023-stlt01), and Lanzhou City High-Level Talent Funding. }

\acknowledgments{The authors would like to express their sincere appreciation to all colleagues whose contributions have informed and supported the work presented in this article.}

\conflictsofinterest{The authors declare no conflicts of interest.}

\reftitle{References}

\bibliography{reference}

\end{document}